\documentclass[conference]{IEEEtran}
\IEEEoverridecommandlockouts
\usepackage{cite}
\usepackage{longtable} 
\usepackage{booktabs} 
\usepackage{amsmath,amssymb,amsfonts}
\usepackage{algorithmic}
\usepackage{graphicx}
\usepackage{textcomp}
\usepackage{xcolor}
\def\BibTeX{{\rm B\kern-.05em{\sc i\kern-.025em b}\kern-.08em
    T\kern-.1667em\lower.7ex\hbox{E}\kern-.125emX}}
\begin{document}

\title{ML Model to Identify Neurological, Respiratory,  Voice, and Mood Disorders from Voice Signals\\
}
\author{\IEEEauthorblockN{Dylan James Iverson and Masudul Imtiaz}
\IEEEauthorblockA{\textit{Department of Electrical and Computer Engineering} \\
\textit{Clarkson University}\\
Potsdam, NY, USA \\
iversodj@clarkson.edu, mimtiaz@clarkson.edu }
}

\maketitle

\begin{abstract}
Machine learning models offer advancements and streamlining of medical diagnose by providing a cost efficient, noninvasive way to detect and diagnose an individual for Neurological, Respiratory, Voice, and Mood Disorders. This study investigates whether a speech-based model can use acoustic biomarkers in such a way to detect and pre-screen speakers for broad clinical categories. We use the Bridge2AI Dataset\cite{Bensoussan2026}, which contains 17 different diagnoses that we can split into 4 broad categories.
\end{abstract}

\begin{IEEEkeywords}
Speech Detection, Medical prescreening machine learning,
acoustic features
\end{IEEEkeywords}

\section{Introduction}
   The goal of this project is to explore using voice recordings as a way of identifying if a speaker is likely to be afflicted with a Respiratory, Neurological, Voice, or Mood Disorder. Many disorders that fall under these categories can leave deviations in the acoustics of how the patient speaks. We can use these acoustic clues in a voice recording to perform a noninvasive prescreening to identify whether a patient should undergo more precise tests.
   The main objective of this project will be to use the Bridge2AI-Voice dataset from PhysioNet, a dataset focused on supporting the development of healthcare tools, to create a classical ML model that can classify a client as either having or not having an affliction in that category. Once that is done, we will also identify the likely specific diagnosis under which they fall.
\subsection{Diagnosis Summary and Broad Category}
Below is a list of how we define our 4 categories and which diagnoses in our dataset fall under them.

\textbf{Respiratory:} "A type of disease that affects the lungs and other parts of the respiratory system." \cite{NCIresp}. The conditions in our training set for this category are Airway Stenosis,  Chronic Obstructive Pulmonary Disease (COPD) and asthma, Benign Lesions, and Unexplained chronic coughs. Precancerous Lesions 

\textbf{Neurological:} "Neurological disorders are conditions that target how your nervous system (brain, spinal cord, and nerves) functions. " \cite{CCneuro}. The conditions in our training set for this category are Amyotrophic lateral sclerosis (ALS), Laryngeal Dystonia, Parkinson's disease, Cognitive Impairment,  and Unilateral Vocal Fold Paralysis

\textbf{Voice:} "A voice disorder occurs when voice quality, pitch, and loudness differ or are inappropriate for an individual’s age, gender, cultural background, or geographic location " \cite{ASHAvoice}. The conditions in our training set for this category are Laryngeal Dystonia, Unilateral Vocal Fold Paralysis, Benign Lesions, Glottic insufficiency, Laryngeal Cancer, Laryngitis, Muscle tension dysphonia, Precancerous lesions 

\textbf{Mood:} "A mood disorder is a mental health condition that primarily affects your emotional state.  " \cite{CCmood}. The conditions in our training set for this category are Anxiety, Bipolar Disorder, Depression

One thing to note is that some disorders fall under more than one category, for example, Laryngeal Dystonia. Dystonia is a neurological movement disorder which is "thought to originate from abnormal signaling between the brain and muscles"\cite{Rochesterdystonia}. Laryngeal Dystonia, sometimes also called Respiratory dystonia, is a speech-related dystonia that affects the muscles involved in breathing. Based on this description, we can see it is a Neurological, Respiratory, and Voice disorder. 

\subsection{Previous and Relevant Literature}
    Numerous examples of similar research have been done using Machine learning trained on voice datasets to identify health conditions in the past. Most of the research has been on the analysis of detecting specific diseases. Examples include things such as  Parkinson's \cite{Xu2025}.  and Depression \cite{Yeh2026}. 
    
    The study of Parkinson's was very useful in setting a precedent for this research. Xu and the other researchers were already able to develop a reliable model, finding Jitter, Shimmer, and Noise to Harmonics (NHR) to be reliable biomarkers to point to Parkinson's. They also reference how these findings fit the results of other similar studies. This gives a strong basis that these biomarkers will be helpful for our model, at least in determining neurological disorders such as Parkinson's.
    
    Xu's team also tested "several machine learning algorithms, including K-Nearest Neighbors (KNN), Support Vector Machine (SVM), Decision Trees, Random Forests, and Neural Networks" \cite{Xu2025} finding that Gradient Boosting Algorithms and Random forests had superior performance to the others and minimized the amount of false negatives the test gave.
    
    One key issue with this research is a risk of data leakage. The study had 31 participants, with around 6 recordings each. They performed a 70-30 split on 195 recordings, putting 137 in the training set, and used 58 for the test. The issue is that the data was split randomly by recording rather than by person. That means one person may have some of their recordings in training, and when the model sees them in test, it will "recognize" that subject from its test data, training on the subject rather than the condition. We will ensure we document how we avoid this in our project.
    
    Another issue with the training was the division of subjects. The recordings were unevenly weighted with 147 PD recordings and only 48 healthy recordings. This means if the models simply guess Parkinson's for every guess, it would be correct 75 percent of the time. While I originally thought this was an issue, Xu was able to partially address this issue with something called Synthetic Minority Oversampling Technique (SMOTE). SMOTE is a technique that takes features from the minority cases and generates new synthetic examples that combine features of the target case with features of the nearest neighbors\cite{ChawlaSmote}. Essentially, they synthesized new data to balance out the dataset.

\section{Methodology }
    For this project, we would test 3 model types: Random Forest, SVM, and Logistic Regression. Each of these was tested for 4 different categories, for a total of 12 models. We used GridSearchCV to determine the best combination of specs for each of the 12 models. Since we have 740 different tasks we could train on, we will only take the task that was previously identified as the best for each category. An earlier experiment repeated random-forest task selection over 10 random seeds to identify which task gave the best results. Only tasks that were completed by at least 80\% of every group were considered, leaving us with 28 core tasks shown in Table 5. Since some of the categories had tasks tied for highest, I used some discretion in my choice, as described in Table 1.
    \begin{table}[hbt!]
  \centering
  \caption{Speech Task Used for Each Category}
  \label{tab:taskChoice}
  \footnotesize
  \begin{tabular}{|l|p{2.6cm}|p{3.6cm}|}
    \hline
      \textbf{Category} & \textbf{Task} & \textbf{Reasoning} \\
    \hline
      Respiratory  & respiration-and-cough-cough-1 & Selected in 3 of 10 seeds; highest mean CV AUC (0.683). \\
    \hline
      Neurological & free-speech-1 & Selected in 5 of 10 seeds; highest mean CV AUC (0.760). \\
    \hline
      Voice        & story-recall & Tied with diadochokinesis-ta (3 of 10 seeds each); higher mean CV AUC (0.725 vs.\ 0.713). Similar connected-speech tasks (rainbow passage, free speech) also ranked highly. \\
    \hline
      Mood         & diadochokinesis-buttercup & Tied with loudness and respiration-and-cough-breath-2 (2 of 10 seeds each); highest mean CV AUC (0.774, tied with breath-2). \\
    \hline
  \end{tabular}
\end{table}
  
\subsection{The Bridge 2AI Dataset}
    The Bridge2AI-Voice dataset was preprocessed, comprising 32,535 recordings, with participants recording 740 different tasks. The preprocessed data was put into a table with 128 static features each, which we will train our 12 models on.

\subsection{The Data Split}
   For this paper, we will split our data with 80\% for training and 20\% for testing. This gives us the maximum amount of training data while setting aside a reasonable amount to test. Validation is done using a k-fold method with a k value of 5.
   
    We split up our data into the 4 overarching categories along with a control category. We then made a dataset with 6 columns with a total of 828 Participants. the formatting of this table is shown in Table 2.

\begin{table}[hbt!] 
  \centering
  \caption{Dataset Format}
  \label{tab:dataset_def}
  \begin{tabular}{|c|c|c|c|c|c|}
    \hline
    Participant& Respiratory& Neurological & Voice& Mood & Control\\
    \hline
    ID Number& 0 or 1& 0 or 1& 0 or 1& 0 or 1 & 0 or 1 \\\hline
  \end{tabular}
\end{table}

Of our 828 Participants,  5 participant ID's appeared as both control and falling under one of the other 4 categories. The dataset defined control as someone with no condition, so these 5 participants were excluded for having an uncertain designation. This left us with 823 remaining participants to train on.

Each category was treated as its own yes/no model. This is to account for it being possible for an individual to be in multiple categories at once. These are really 4 distinct questions we are asking. For each model, we balanced the number of people in the category with the number of people not in the category. For Mood, the 62 participants with a mood disorder were matched with 62 randomly chosen participants without a mood disorder; after the 80/20 split, 99 were used for training (50 with mood disorders) and 25 for testing. This will prevent the issue of majority bias, especially in the Mood category.
\section{Hyperparameter Tuning and Feature Importance}

\begin{table*}[hbt!]
  \centering
  \caption{Best Hyperparameters Selected by Grid Search, with Mean Training and Validation Accuracy Over 5 Folds}
  \label{tab:bestSettings}
  \footnotesize
  \begin{tabular}{|l|l|p{8.2cm}|c|c|}
    \hline
      \textbf{Category} & \textbf{Model} & \textbf{Best settings} & \textbf{Train mean} & \textbf{Val mean} \\
    \hline
      Respiratory  & RF  & max\_depth=5, max\_features=0.3, min\_samples\_leaf=1, n\_estimators=300   & 0.994 & 0.674 \\
                   & SVM & C=1, gamma=scale, scaler=min-max                                          & 0.758 & 0.662 \\
                   & LR  & C=1, penalty=L1, scaler=min-max                                           & 0.742 & 0.669 \\
    \hline
      Neurological & RF  & max\_depth=10, max\_features=0.3, min\_samples\_leaf=5, n\_estimators=100  & 0.987 & 0.709 \\
                   & SVM & C=1, gamma=scale, scaler=min-max                                          & 0.765 & 0.707 \\
                   & LR  & C=1, penalty=L2, scaler=min-max                                           & 0.751 & 0.699 \\
    \hline
      Voice        & RF  & max\_depth=10, max\_features=sqrt, min\_samples\_leaf=5, n\_estimators=100 & 0.969 & 0.678 \\
                   & SVM & C=10, gamma=0.001, scaler=z-score                                         & 0.793 & 0.664 \\
                   & LR  & C=0.1, penalty=L2, scaler=min-max                                         & 0.701 & 0.664 \\
    \hline
      Mood         & RF  & max\_depth=None, max\_features=0.3, min\_samples\_leaf=1, n\_estimators=300 & 1.000 & 0.758 \\
                   & SVM & C=10, gamma=scale, scaler=z-score                                         & 1.000 & 0.698 \\
                   & LR  & C=1, penalty=L1, scaler=z-score                                           & 0.985 & 0.717 \\
    \hline
  \end{tabular}
  \\[2pt]
  {\footnotesize RF = random forest; SVM = support vector machine; LR = logistic regression; z-score = StandardScaler; min-max = MinMaxScaler.}
\end{table*}
GridSearchCV allows us to create a grid of potential parameters and builds every possible combination. We then compare the 5-fold balanced validation accuracy to determine the optimal combination. This tuning is done on the training set only; we never use the test set until we have decided on all parameters. Once we have calculated the optimal combination of hyperparameters, that combination is then retrained on all training participants and evaluated once on the test set. 

This is a total of 36 Random Forest models, 24 SVM models, and 20 Logistic Regression models being created 5 times (5 folds) for each of our 4 categories, for a total of 1600 models. We could have tuned other parameters, but each added hyperparameter multiplies the number of combinations by the number of values tried. For example, we could have tested both true and false for bootstrap in the random forest models; however, this would have added a total of 720 additional models just to tune one additional true/false parameter..

Feature importance was tested using scikit-learn's permutation importance on the test set. For each feature, we scramble the data among participants, and the resulting drop in balanced accuracy was recorded . If there is a big drop in accuracy, then that feature is important for the model making an accurate evaluation. If there is no drop at all, then the feature is not influencing the models decision. We repeated this shuffle 20 times and averaged the drops to avoid a single shuffle being not indicative of overall importance.  The top 5 features for each model can be found in Table 9. 

\section{The Random Forest Model}
A random forest is a combination of multiple decision trees holding a vote to determine the outcome of the model. We used scikit-learn's RandomForestClassifier. 

In Table 3, we saw that Grid search most often selected max\_features = 0.3 and, for Respiratory, Neurological, and Voice, limited tree depth or leaf size, settings that restrict memorization. Mood did not limit tree depth, which, in addition to its smaller sample size, explains the unrealistically high Training accuracy, since when depth is limitless the random forest models commonly overfit.

In general though Random Forest models showed the strongest signs of overfitting, with training accuracy of 0.97–1.00 compared with validation accuracy of 0.67–0.76. However, this validation accuracy is within the same realm as the other models, which had validation accuracies between 0.66-0.71.

Random Forest tied with Logistic Regression for the highest test accuracy for Mood (0.760) and Neurological (0.689) conditions. 
\section{The SVM Model}
The SVM model (Support Vector Machine) plots every data point in a multi-dimensional space where each feature represents a coordinate. It then draws a boundary separating the subjects that fit the category from those who don't. 

While Random Forest does not care about the scale of features, SVM and logistic regression both do. So, we had to either scale using Z-Score or normalize from 0-1. We left this decision up to the GridSearchCV. Interestingly, min-max was ideal for respiratory and neurological, while z-score was best for mood and voice.

The SVM model gave us the highest test accuracy for Voice (0.645)
\section{The Logistic Regression Model}
Logistic Regression is a method that predicts the probability of an event happening. It fits the model to an S-shaped curve. It assigns a weight to each feature, sums the weights, and converts that to how likely the participant is to be a member of the category.

With 128 features and relatively few participants, there is a risk of the model tuning the weights so high that it overfits to the data. To prevent this we apply a tax on large weights. Voice and Neurological had the best performance with a tax that heavily penalizes larger weights but doesn't fully drop features, while Mood and respiratory worked better when unimportant features were dropped entirely.

Despite being a simpler model than random forests. it tied with Random Forest for the highest test accuracy for Mood (0.760) and Neurological (0.689) conditions.  It also had the highest test accuracy for Respiratory (0.711). 

\section{Model Comparisons}

If we use test accuracy as our metric, the best model differed by category: logistic regression for Respiratory (0.711), SVM for Voice (0.645), and a tie between random forest and logistic regression for Neurological (0.689) and Mood (0.760). These differences are relatively small, indicating that the performance between the three models was close.
\begin{figure*}
    \centering
    \includegraphics[width=0.6\linewidth]{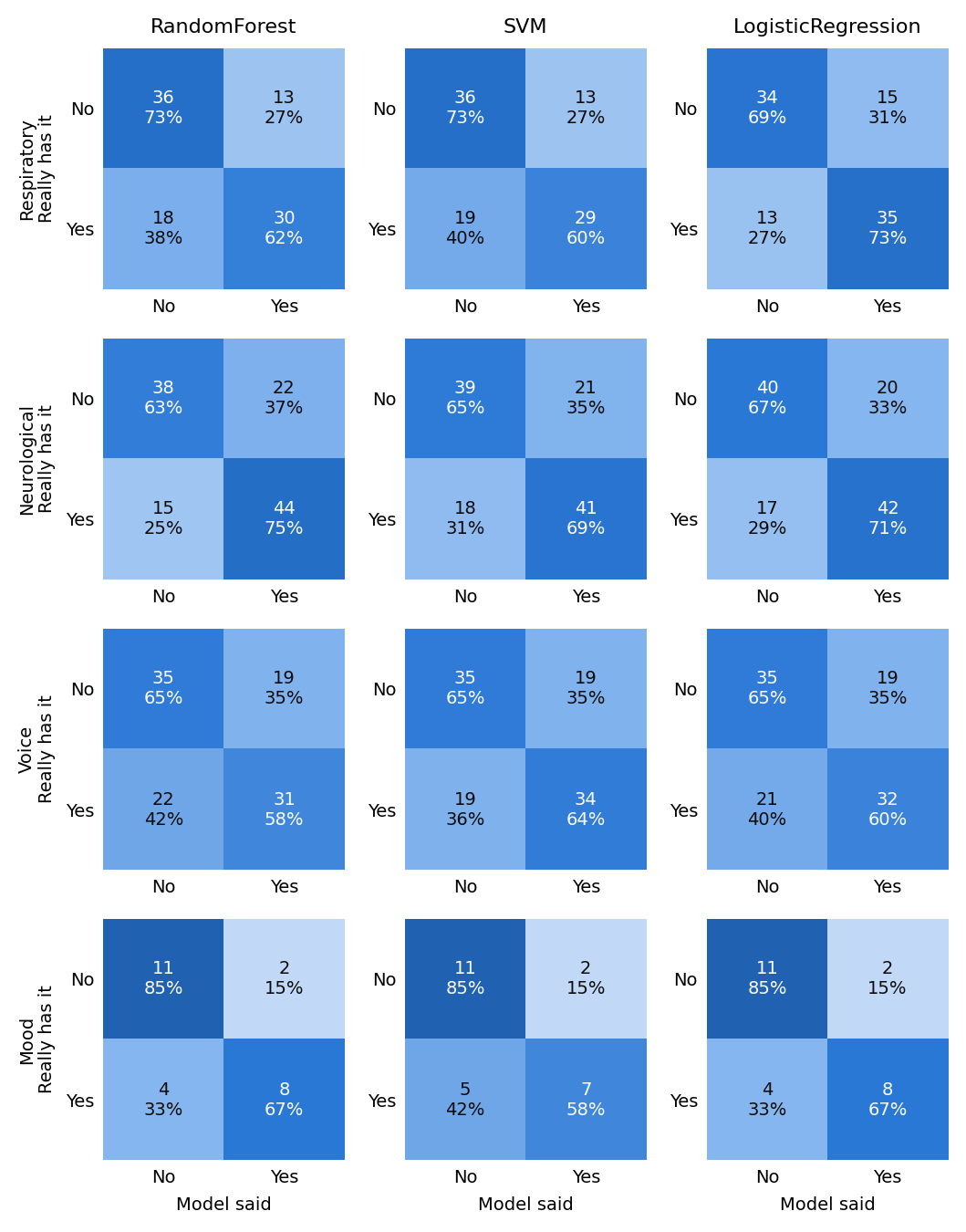}
    \caption{Confusion Matrices on Test Accuracy }
    \label{fig:placeholder}
\end{figure*}

If we look at the Confusion matrix, we can see the diagonal trend in all 12 matrices, indicating all models work in some respect since they guess correctly more often than they guess wrong. One clear issue is that all Mood models trend to say "No" significantly more often, and all Neurological models tend to say "Yes" more often. For prescreening a medical condition a false positive is preferable to a false negative. There are a few possible reasons for these unbalanced results.

Mood disorders vary a lot, and it may not be appropriate to put something like anxiety and depression together as a part of the same group since if they do affect voice, they may affect it in opposite ways. Depression can make speech slower, quieter, and less expressive, while anxiety could do the opposite. Bipolar can do both depending on the day. Putting all three in the same group may make sense in a categorical way, but may not actually be useful for screening. Which brings up another point that, unlike a lot of other conditions, mood disorders don't physically affect the vocal cords in the same way that parkinsons does. This is where, again vocal analysis may not be a fitting tool for mood disorder screening. 

For neurological, the tendency is to false positives. May in part be due to our method of selecting non-participants. We compared neurological vs. non-neurological, but those non-neurological may have had mood, respiratory, or voice conditions that may affect the same features that our neurological features depend on. The other possibility is a confounder; since neurological disorders tend to correlate with age, it's possible the model is flagging older individuals simply because they have the traits of an older individual, since that would also affect things like shimmer and overall voice quality. 

If we compare Train, Test, and Validation Accuracy, we see clear examples of overfitting. Training accuracy was 0.97–1.00 for every random forest and every Mood model. This, combined with a high delta between training and test, indicates memorization of the training participants. For random forests, this reflects the method itself, since fully grown trees fit training data closely. For Mood, it reflects limited data since we only had 99 training participants for 128 features. For mood, all three models, including the simpler logistic regression, could separate the training set almost perfectly; this could be fixed by cutting out features or obtaining more mood data.
While Training Accuracy is an unreliable measurement of model performance, Validation accuracy was a close match. 11 of the 12 models had the validation accuracy differ from test accuracy by less than 0.045; even the one outlier, the Random Forest Voice model, still only differed by 0.061. In addition, the Standard deviation between folds all fell below 0.059, indicating that the way train and validation were split did not significantly matter.

\begin{table}[hbt!]
  \centering
  \caption{Training, Validation, and Test Accuracy of Each Model}
  \label{tab:overfit}
  \scriptsize
  \setlength{\tabcolsep}{2.5pt}
  \renewcommand{\arraystretch}{1.15}
  \begin{tabular}{|l|l|c|c|c|c|c|c|}
    \hline
      \textbf{Category} & \textbf{Model} & \textbf{Train} & \textbf{Val} & \textbf{Val SD} & \textbf{Test} & \shortstack{\textbf{Train}\\\textbf{$-$Test}} & \shortstack{\textbf{Val}\\\textbf{$-$Test}} \\
    \hline
      Respiratory  & RF  & 0.994 & 0.674 & 0.043 & 0.680 & 0.313 & $-$0.006 \\
                   & SVM & 0.758 & 0.662 & 0.049 & 0.670 & 0.088 & $-$0.008 \\
                   & LR  & 0.742 & 0.669 & 0.047 & 0.711 & 0.030 & $-$0.042 \\
    \hline
      Neurological & RF  & 0.987 & 0.709 & 0.031 & 0.689 & 0.298 & 0.020 \\
                   & SVM & 0.765 & 0.707 & 0.019 & 0.672 & 0.092 & 0.035 \\
                   & LR  & 0.751 & 0.699 & 0.027 & 0.689 & 0.061 & 0.010 \\
    \hline
      Voice        & RF  & 0.969 & 0.678 & 0.044 & 0.617 & 0.352 & 0.061 \\
                   & SVM & 0.793 & 0.664 & 0.030 & 0.645 & 0.148 & 0.019 \\
                   & LR  & 0.701 & 0.664 & 0.041 & 0.626 & 0.075 & 0.037 \\
    \hline
      Mood         & RF  & 1.000 & 0.758 & 0.057 & 0.760 & 0.240 & $-$0.002 \\
                   & SVM & 1.000 & 0.698 & 0.051 & 0.720 & 0.280 & $-$0.022 \\
                   & LR  & 0.985 & 0.717 & 0.059 & 0.760 & 0.225 & $-$0.043 \\
    \hline
  \end{tabular}
  \\[2pt]
  {\scriptsize RF = random forest; SVM = support vector machine; LR = logistic regression. Train and Val are means over the 5 folds.}
\end{table}

\section{Refined SVM Model}
Now that we have done a comparison on a basic version of the three different model options, we choose one to go further in depth. SVM was chosen since it, for the most part, performed as well as or better than the other models. Here we will focus on the SVM model by cutting out 20\% for the test and relying on the GridSearchCV return\_train\_score to do our validation; this lets the model train on more participants in every fold, which matters most for the smaller categories: Mood now uses all 124 balanced participants instead of 99. Additionally, the hyperparameter grid was made more thorough.

The hyperparameter grid was refined and tested on both an RBF kernel and a linear kernel. For both, C was tested at 0.01, 0.03, 0.1, 0.3, 1, 3, and 10, and both z-score and min-max scaling were tried. For the RBF kernel, gamma was tested at "scale", 0.0003, 0.001, 0.003, 0.01, 0.03, and 0.1. This gave 112 combinations per category (98 RBF and 14 linear), each trained and validated on all five folds, for 2,240 model fits in total. 

Table 5 shows the results. All four categories selected the RBF kernel. Respiratory selected C = 10, gamma = 0.03 with min-max scaling. Neurological selected C = 10, gamma = scale with min-max scaling. Voice selected C = 1, gamma = scale with z-score scaling. Mood selected C = 10, gamma = scale with z-score scaling. It is also worth noting that the Validation mean was significantly lower than the training mean; this indicates there is a level of overfitting in our model.

\begin{table*}[hbt!]
  \centering
  \caption{Best Hyperparameters Selected by Grid Search, with Mean Training and Validation Accuracy Over 5 Folds}
  \label{tab:svmBest}
  \footnotesize
  \begin{tabular}{|l|l|p{8.2cm}|c|c|}
    \hline
      \textbf{Category} & \textbf{Model} & \textbf{Best settings} & \textbf{Train mean} & \textbf{Val mean} \\
    \hline
      Respiratory  & SVM& C=10, gamma=0.03, kernel=rbf, scaler=MinMaxScaler& 0.798& 0.669\\
    \hline
      Neurological & SVM& C=10, gamma=scale, kernel=rbf, scaler=MinMaxScaler& 0.878& 0.712\\\hline
                   Voice& SVM & C=1, gamma=scale, kernel=rbf, scaler=StandardScaler& 0.827& 0.658\\\hline
 Mood& SVM& C=10, gamma=scale, kernel=rbf, scaler=StandardScaler& 1.000&0.774\\
    \hline
  \end{tabular}
  \\[2pt]
  {\footnotesize RF = random forest; SVM = support vector machine; LR = logistic regression; z-score = StandardScaler; min-max = MinMaxScaler.}
\end{table*}

\begin{figure*}
    \centering
    \includegraphics[width=0.6\linewidth]{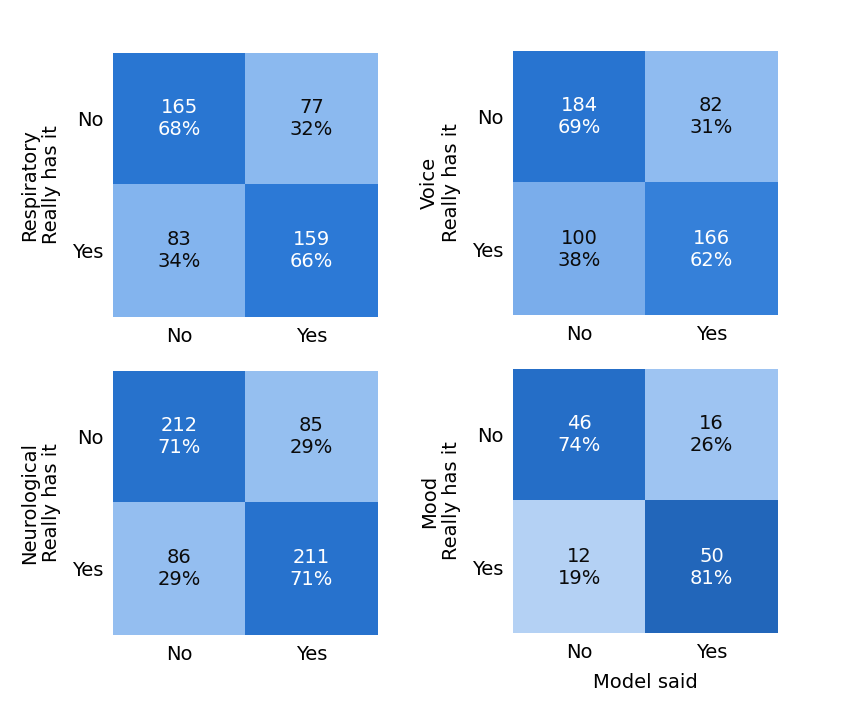}
    \caption{Refined SVM Model Confusion Matrix}
    \label{fig:cmSVM}
\end{figure*}
The refined SVM was more often right than wrong for all categories. There are some differences from the previous model that I did not expect. Respiratory now identifies more participants with the condition at the cost of more false positives. Previously, neurological had a higher chance for false positives, but now it is an even split with an overall increase in accuracy. Voice accuracy did not change too much however it does Identify diagnosed people as having the condition with 2\% less accuracy, and healthy people as not having it 4\% more, previously Voice was an even split but not slightly favors false. Previously, mood had a very heavy lean to say "No," giving false negatives 42\% of the time. This has been dropped to 19\%, and accurately identifying the condition moved from 58\% to 81\%. This came with the tradeoff of false positives being 11\% more likely.

\section*{Conclusion}

This project looked into testing 3 machine learning model types to pre-screen speakers for respiratory, neurological, voice, and mood disorders. We trained all these models using the acoustic features provided by the Bridge2AI-Voice dataset. The machine learning types chosen were Random Forest, SVM, and Logistic Regression, and the scripting could be expanded later for additional models.

Rather than using Python defaults,  models were tuned using GridSearchCV and a 5-fold cross-validation method. We initially split our speakers into an 80-20 split into train and test. Whenever we split data either into train and test, or into train and validation, we ensured that no speaker was in both groups. This prevents speaker leakage and over-optimistic results.

No single model was consistently best, although logistic regression had the highest, or tied for the highest, test accuracy for 3 out of the 4 groups. Random forests were able to  fit their training data nearly perfectly without improving test accuracy, and  Mood, which was the smallest category, caused every model to overfit because it had fewer training participants (99) than Vocal Features (128). I think we can see that the quantity of training data matters more than the exact model used.

Finally, we created a new SVM model using the lessons learned from the other 3. We trained it on 25\% more data and used a more fine-tuned grid search for our optimization. The refined SVM reached validation accuracies of 0.67 (Respiratory), 0.71 (Neurological), 0.66 (Voice), and 0.77 (Mood). For three categories, this was within 0.01 of the initial SVM. The finer grid mainly increased training accuracy, showing tuning brought little benefit. Mood improved the most, going from 0.698 to 0.77. This is likely largely from using more participants rather than changes in hyperparameters. 

All in all, mood was the hardest to get a reliable model for. One issue may be the sample size of people with mood disorders. With only 62 participants with mood disorders, there were fewer people per class than voice features (128), making it easy for the models to memorize the training group. 

Another possibility is that trying to codify "Mood" disorders in this way may be inherently flawed due to them manifesting vocal features in sometimes completely opposite ways. For example, in doing reading on similar research, Low, Bentley \& Ghosh \cite{Low2020} did a paper titled "Automated assessment of psychiatric disorders using speech" and found that depression was linked to a decrease in f0 and anxiety was linked to an increase in f0. Checking for each diagnosis individually may prove a better architecture.

Another note from Low, Bentley \& Ghosh\cite{Low2020} was that "Some psychiatric medications have been shown to produce dry mouth, tremors, and dyskinesia, which impact speech."  This is something I had not considered before, but was brought up again by another paper by Cummins on "A review of depression and suicide risk assessment using speech analysis" \cite{Cummins2015}, who noted, "the presence of medication in a speech-based dataset is a strong confounding factor." When the data for this dataset was collected, it was collected on people who were already diagnosed, and possibly already on the appropriate medications. This means it is entirely possible we have a hidden source of confounding bias. Since a real-world application would take audio of undiagnosed people, it is a risk that the true accuracy may be less than this paper shows.

Future work could combine several speech tasks per participant, add further model types, extend to diagnosis-level classification rather than the broad groups, and explore the risk of vocal features being induced by medication as a confounding variable.

\begin{table*}[hbt!]
  \centering
  \caption{Top 5 Features for Each Category and Model (Permutation Importance on the Test Set)}
  \label{tab:topFeatures}
  \scriptsize
  \begin{tabular}{|l|p{4.9cm}|p{4.9cm}|p{4.9cm}|}
    \hline
      \textbf{Category} & \textbf{Random Forest} & \textbf{SVM} & \textbf{Logistic Regression} \\
    \hline
      Respiratory & 1.~hammarbergIndexUV\_sma3nz\_amean \newline 2.~mfcc2\_sma3\_amean \newline 3.~logRelF0-H1-A3\_sma3nz\_stddevNorm \newline 4.~duration \newline 5.~F2frequency\_sma3nz\_amean & 1.~mfcc3\_sma3\_amean \newline 2.~cepstral\_peak\_prominence\_std \newline 3.~mfcc3V\_sma3nz\_amean \newline 4.~F1frequency\_sma3nz\_amean \newline 5.~articulation\_rate & 1.~mfcc3\_sma3\_amean \newline 2.~pause\_rate \newline 3.~VoicedSegmentsPerSec \newline 4.~hammarbergIndexUV\_sma3nz\_amean \newline 5.~mfcc2\_sma3\_amean \\
    \hline
      Neurological & 1.~localDB\_shimmer \newline 2.~apq11\_shimmer \newline 3.~MeanVoicedSegmentLengthSec \newline 4.~slopeUV0-500\_sma3nz\_amean \newline 5.~articulation\_rate & 1.~std\_hnr\_db \newline 2.~apq11\_shimmer \newline 3.~duration \newline 4.~spectral\_tilt \newline 5.~localDB\_shimmer & 1.~loudnessPeaksPerSec \newline 2.~std\_hnr\_db \newline 3.~pause\_rate \newline 4.~spectral\_skewness \newline 5.~spectralFluxV\_sma3nz\_amean \\
    \hline
      Voice & 1.~cepstral\_peak\_prominence\_std \newline 2.~mfcc1V\_sma3nz\_amean \newline 3.~std\_intensity\_db \newline 4.~spectralFluxV\_sma3nz\_amean \newline 5.~loudness\_sma3\_stddevRisingSlope & 1.~F2bandwidth\_sma3nz\_stddevNorm \newline 2.~std\_f0\_hertz \newline 3.~mfcc4V\_sma3nz\_amean \newline 4.~mean\_f0\_hertz \newline 5.~loudness\_sma3\_stddevFallingSlope & 1.~mfcc3V\_sma3nz\_amean \newline 2.~pause\_rate \newline 3.~VoicedSegmentsPerSec \newline 4.~mfcc2V\_sma3nz\_amean \newline 5.~spectral\_tilt \\
    \hline
      Mood & 1.~StddevUnvoicedSegmentLength \newline 2.~loudnessPeaksPerSec \newline 3.~mfcc1\_sma3\_stddevNorm \newline 4.~slopeUV500-1500\_sma3nz\_amean \newline 5.~slopeUV0-500\_sma3nz\_amean & 1.~pause\_rate \newline 2.~spectralFluxUV\_sma3nz\_amean \newline 3.~spectralFlux\_sma3\_amean \newline 4.~mfcc3\_sma3\_stddevNorm \newline 5.~spectralFluxV\_sma3nz\_amean & 1.~alphaRatioUV\_sma3nz\_amean \newline 2.~mfcc1\_sma3\_stddevNorm \newline 3.~jitterLocal\_sma3nz\_amean \newline 4.~std\_b2\_loc \newline 5.~cepstral\_peak\_prominence\_std \\
    \hline
  \end{tabular}
\end{table*}

\begin{table*}[hbt!] 
  \centering
  \caption{The Core Tasks}
  \label{tab:core_tasks}
  \small
  \begin{tabular}{lll}
    \hline
    diadochokinesis-buttercup & glides-low-to-high       & respiration-and-cough-cough-1 \\
    diadochokinesis-ka        & loudness                 & respiration-and-cough-cough-2 \\
    diadochokinesis-pa        & maximum-phonation-time-1 & respiration-and-cough-fivebreaths-1 \\
    diadochokinesis-pataka    & maximum-phonation-time-2 & respiration-and-cough-fivebreaths-2 \\
    diadochokinesis-ta        & maximum-phonation-time-3 & respiration-and-cough-fivebreaths-3 \\
    free-speech-1             & picture-description      & respiration-and-cough-fivebreaths-4 \\
    free-speech-2             & prolonged-vowel          & respiration-and-cough-threequickbreaths-1 \\
    free-speech-3             & rainbow-passage          & respiration-and-cough-threequickbreaths-2 \\
    glides-high-to-low        & respiration-and-cough-breath-1 & story-recall \\
                              & respiration-and-cough-breath-2 & \\
    \hline
  \end{tabular}
\end{table*}


\begin{thebibliography}{00}

\bibitem{Bensoussan2026} Y. Bensoussan, A. Sigaras, A. Rameau, O. Elemento, M. Powell, D. Dorr, P. Payne, V. Ravitsky, J.-C. Belisle-Pipon, R. Bahr, \textit{et al.}, ``Bridge2AI-Voice: An ethically-sourced, diverse voice dataset linked to health information,'' version 3.1.0, PhysioNet, 2026, RRID:SCR 007345, doi: 10.13026/8xbn-nq66.

\bibitem{Xu2025} H. Xu, W. Xie, M. Pang, Y. Li, L. Jin, F. Huang, and X. Shao, ``Non-invasive detection of Parkinson’s disease based on speech analysis and interpretable machine learning,'' \textit{Front. Aging Neurosci.}, vol. 17, art. 1586273, Apr. 2025, doi: 10.3389/fnagi.2025.1586273.

\bibitem{Yeh2026} H.-C. Yeh, L. Sun, A. Mahapatra, S. S. Chandra, E. M. Provost, and B. Sisman, ``Who is speaking or who is depressed? A controlled study of speaker leakage in speech-based depression detection,'' arXiv:2604.14354 [eess.AS], Apr. 2026

\bibitem{ASHAvoice} American Speech-Language-Hearing Association, ``Voice disorders,'' ASHA Practice Portal. Accessed: Oct. 3, 2026. [Online].

\bibitem{CCneuro} Cleveland Clinic, ``Neurological disorders: What they are, symptoms \textbackslash{}\& types,'' Jul. 11, 2024. Accessed: Oct. 3, 2026. [Online].

\bibitem{CCmood} Cleveland Clinic, ``Mood disorders: What they are, symptoms \textbackslash{}\& treatment,'' Aug. 4, 2022. Accessed: Oct. 3, 2026. [Online]. 

\bibitem{NCIresp} National Cancer Institute, ``Respiratory disease,'' in NCI Dictionary of Cancer Terms. Accessed: Oct. 3, 2026. [Online]. 

\bibitem{Rochesterdystonia} University of Rochester Medicine, ``Dystonia'' in Conditions and Treatments. Accessed: Oct. 3, 2026. [Online]. 

\bibitem{ChawlaSmote} Journal of Artificial Intelligence Research, `` SMOTE: Synthetic Minority Over-sampling Technique ''  Accessed: Oct. 10, 2026. [Online]. 

\bibitem{Low2020} D. M. Low, K. H. Bentley, and S. S. Ghosh, ``Automated assessment of psychiatric disorders using speech: A systematic review,'' \textit{Laryngoscope Investig. Otolaryngol.}, vol. 5, no. 1, pp. 96--116, 2020, doi: 10.1002/lio2.354.

\bibitem{Cummins2015} N. Cummins, S. Scherer, J. Krajewski, S. Schnieder, J. Epps, and T. F. Quatieri, ``A review of depression and suicide risk assessment using speech analysis,'' \textit{Speech Commun.}, vol. 71, pp. 10--49, 


\end{thebibliography}
\end{document}